\documentclass[conference]{IEEEtran}
\IEEEoverridecommandlockouts

\usepackage{cite}
\usepackage{amsmath,amssymb,amsfonts}
\usepackage{algorithmic}
\usepackage{graphicx}
\usepackage{textcomp}
\usepackage{xcolor}
\usepackage{array}
\usepackage{makecell}
\usepackage{filecontents}
\usepackage{comment}
\usepackage{booktabs}
\usepackage{amssymb}
\usepackage[ruled,vlined]{algorithm2e}
\usepackage{multirow}
\usepackage{tabularx}
\usepackage{array}
\usepackage{makecell}
\usepackage[normalem]{ulem}
\usepackage{url}

\def\BibTeX{{\rm B\kern-.05em{\sc i\kern-.025em b}\kern-.08em
    T\kern-.1667em\lower.7ex\hbox{E}\kern-.125emX}}
\begin{document}
\bstctlcite{IEEEexample:BSTcontrol}
\title{Beyond Detection: How Reliable Are LLMs in Android Malware Analysis?\\


\thanks{This work is supported by The Scientific and Technological Research Council of Türkiye (TÜBİTAK) 1515 Frontier R\&D Laboratories Support Program for Türk Telekom 6G R\&D Lab under project number 5249902. Conference participation is supported by TÜBİTAK under the 2224-A Program.}
}

\author{Ozlem Ceviz,
        Sena Cakirli,
        Ali Deveci, and Sevil Sen
\thanks{All authors are with the WISE Lab., Department of Computer Engineering,~Hacettepe University, Ankara, Turkey (e-mail: ozlemceviz@hacettepe.edu.tr;sena\_cakirli@hacettepe.edu.tr; alideveci@hacettepe.edu.tr; ssen@cs.hacettepe.edu.tr.)}
}

\maketitle

\begin{abstract}
Large Language Models (LLMs) have demonstrated strong capabilities in code analysis and understanding, yet their reliability across different Android malware analysis tasks remains insufficiently understood. To investigate this systematically, we evaluate seven open-source LLMs spanning security-specific, code-oriented, and general-purpose models under four prompting strategies. Our evaluation uses 105 Android malware applications with class- and method-level annotations and examines malware detection, method-level localization, data leakage analysis, and MITRE ATT\&CK alignment. The strongest model--prompt configuration is further evaluated on 4,000 AndroZoo applications to assess APK-level generalization. Meta-Llama-3-70B achieves up to 89.2\% class-level accuracy and 97.17\% APK-level accuracy. Across prompting strategies, however, method-level localization reaches at most 25.1\%. Overall, our findings show that strong malware detection does not necessarily translate into equally reliable localization and behavioral analysis. We refer to this discrepancy as the MalMIRAGE effect, which highlights the need for validation of LLM-generated security evidence.

\end{abstract}

\begin{IEEEkeywords}
Large Language Models (LLMs), Android Malware Analysis,
Malicious Code Localization, Data Leakage, MITRE ATT\&CK for Mobile
\end{IEEEkeywords}

\section{Introduction}
Android has become the dominant mobile platform, and its open distribution model makes it an attractive target for malicious activity. Hundreds of thousands of malware variants emerge annually~\cite{statista2023}, with over 142,000 mobile malware installation packages detected in Q2 2025 alone~\cite{statistaDetected}.
Existing malware detection approaches, including machine learning and deep learning-based methods, have improved detection capabilities. However, understanding the malicious behaviors underlying detection results still requires security expertise.

Large Language Models (LLMs) provide new opportunities for malware analysis by analyzing source code and generating human-readable security interpretations~\cite{yuan2023evaluating,chen2023diversevul}. These capabilities have motivated their use in tasks such as code analysis, malware detection, and cybersecurity tasks~\cite{ullah2024llms,zahan2025leveraginglargelanguagemodels}. In Android malware analysis, LLMs offer the potential to go beyond detection by identifying suspicious code and explaining the behaviors that contribute to their predictions.

Prior LLM-based malware analysis studies examine different
representations of Android applications, including statically
extracted features and manifest information~\cite{li2024enhancing,rahali2021malbert,rahalimalbertv2}. Recent studies evaluate the detection performance of
LLM-generated analyses using decompiled code~\cite{fang2024large,he2025benchmarking}.
However, predictive performance alone does not reveal whether
a decision is actually grounded in malicious behavior.
An accurate prediction may still rest on the wrong methods,
on claims without program evidence, or on behavioral
interpretations that do not map to an established threat
taxonomy. This motivates an evaluation beyond
classification accuracy.

To address these gaps, we conduct a systematic evaluation of
LLM-based Android malware analysis using 105 real-world malware applications annotated at both the class and method levels. We evaluate seven open-source LLMs under four prompting strategies. Beyond automated performance measures, four security researchers manually review the outputs of the
best-performing model across all four prompting strategies
to identify recurring decision patterns and failure modes.
For data leakage, we compare LLM-generated claims with
FlowDroid \cite{arzt2014flowdroid} source--sink results. Separately, we assess the
reported behavioral interpretations against the MITRE
ATT\&CK Mobile framework \cite{mitre_attack_mobile} to examine their alignment with established
attack tactics and techniques. Finally, a second-stage
experiment evaluates whether the selected configuration
maintains its detection capability beyond the annotated
malware set using 4,000 applications
from AndroZoo \cite{allix2016androzoo}.

The main contributions of this study are as follows:

\begin{itemize}

\item An expert-driven evaluation of class-level malware detection and method-level localization across seven open-source LLMs and four prompting strategies. 
\item An evaluation of LLM-reported data leakage using
independent FlowDroid \cite{arzt2014flowdroid} source--sink analysis results. 

\item An evaluation of LLM-generated behavioral interpretations using MITRE ATT\&CK for Mobile \cite{mitre_attack_mobile}.
\item An APK-level detection evaluation of the
best-performing model/prompting strategy on 4,000
AndroZoo \cite{allix2016androzoo} applications to assess the generalizability
of the results. 

\end{itemize}

The remainder of this paper is organized as follows.
Section~\ref{sec:related} reviews related work, and
Section~\ref{sec:methodology} describes the methodology.
Section~\ref{sec:evaluation} presents the research questions and experimental setup. Section~\ref{sec:expresults} reports the experimental results, followed by a discussion of the study limitations in Section~\ref{sec:limitations}. Finally, Section~\ref{sec:conclusions} concludes the paper.

\section{Related Work}
\label{sec:related}

Recent studies investigate the use of LLMs for malware detection on different platforms and input types.
In \cite{zahan2025leveraginglargelanguagemodels}, malicious packages in the npm ecosystem are analyzed using GPT-3 and GPT-4. A four-stage prompting strategy combining zero-shot, role-play, and chain-of-thought prompting is adopted.
First, package files are provided to the LLM with
task-specific prompts to generate initial reports.
These reports and the associated code are then
submitted to the model for reassessment. Finally, the generated report is reviewed by a human security
analyst to assess the reported malicious behavior and prioritize suspicious packages based on malware and security-risk scores. GPT-4 achieves a precision of $0.99$ and an F1 score of $0.97$, compared with $0.75$ and $0.85$, respectively, for the CodeQL-based static analysis baseline.

In~\cite{sánchez2024transferlearningpretrainedlarge},
malware detection is investigated using system-call sequences. Six pre-trained language models are evaluated to classify these sequences into malware categories.
Among these models, BigBird achieves the highest
performance, with an accuracy and F1 score of $0.87$.
Results also show that increasing the context
size improves performance.

In~\cite{10670668}, malicious code detection is investigated
directly from Java source code using Dolphin Mixtral.
The source code structure is analyzed to identify different
code components, including malicious code blocks.
The identified blocks are manually examined to
verify the model's output. Results indicate that the model can identify malicious code and outperform the static analysis tools evaluated in the study.

A hybrid approach combining a Random Forest (RF) classifier
with an LLM is proposed in~\cite{Poster}.
RF identifies suspicious behavior in Python code and removes
irrelevant segments. The remaining code is analyzed
by the LLM using role-play, chain-of-thought, and
self-reflection prompting. Among six LLMs, GPT-3.5
achieves the highest performance ($95.83\%$), while
general-purpose LLMs outperform code-specific models
on tasks requiring complex reasoning.

ChatGPT is compared with Android malware detectors, including Drebin~\cite{arp2014drebin},
XMAL~\cite{wu2021xmal}, and MaMaDroid~\cite{mariconti2017mamadroid},
in~\cite{li2024enhancing}. Using static and dynamic features, ChatGPT explains their functionality and potential security
risks without producing a final benign or malicious
classification. The study also reports that traditional
detection methods are sensitive to changes in data
distribution, exhibiting increased false-negative rates
on newly collected malware samples.

MalBERT~\cite{rahali2021malbert} is proposed for Android malware
detection and family classification.
The study uses static analysis on 12,000 benign and 10,000
malicious Android applications. BERT is fine-tuned using
processed manifest text and malware family labels.
The model achieves high accuracy in both malware
detection and family classification.
MalBERT2~\cite{rahalimalbertv2} extends this approach to a larger application
dataset. Both models rely on manifest tokens rather than
source code.

Recent studies have investigated malware analysis using
decompiled Android code. Fang~et~al.~\cite{fang2024large}
evaluate several LLMs on source and obfuscated code,
including a case study of one Android malware
sample. The sample is decompiled into about
900 Java files, which the models analyze individually. GPT-4 outperforms GPT-3.5, but neither model
identifies malicious behavior from individual file
analyses. Malicious behavior is reported only after
these analyses are combined, highlighting the importance
of context. 

CAMA~\cite{he2025benchmarking} evaluates Code LLMs in Android malware analysis. It assesses how these
models understand decompiled Android code through function
summaries, refined function names, and maliciousness scores.
Three metrics, consistency, fidelity, and semantic relevance, assess output reliability. Experiments on 118 samples show that instruction-tuned models, particularly StarChat and CodeLlama, outperform sequence-to-sequence models in malware understanding tasks. The findings highlight limitations in localizing malicious behavior. MalEval \cite{zheng2026maleval} extends this direction by evaluating seven LLMs on 255 Android applications paired with expert-written reports across four auditing tasks. Results show that models often recover plausible behaviors but remain weak in evidence attribution and category-level attribution.

To sum up, prior
Android malware studies differ in input representations
and evaluation methods. Earlier approaches use statically
extracted features or manifest
tokens~\cite{li2024enhancing,rahali2021malbert,rahalimalbertv2}, while recent studies analyze decompiled Android
code~\cite{fang2024large,he2025benchmarking}\cite{zheng2026maleval}.
In contrast , our study evaluates malware detection
and method-level localization using expert-annotated
ground truth (GT). We further identify recurring decision
patterns and failure modes, compare reported data leaks
with independent FlowDroid \cite{arzt2014flowdroid} source--sink evidence,
and assess behavioral interpretations against
MITRE ATT\&CK for Mobile \cite{mitre_attack_mobile}.

\section{Methodology}
\label{sec:methodology}

\begin{figure*}[ht!]
    \centering
    \includegraphics[width=0.77\textwidth]{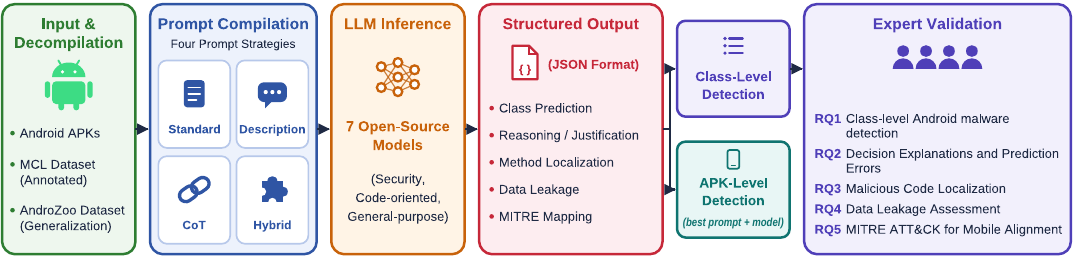}
     \vspace{-2mm}
    \caption{Overview of the proposed two-stage evaluation framework.}
    \label{fig:model_architecture}
    \vspace{-4mm}
\end{figure*}

The workflow is shown in Figure~\ref{fig:model_architecture}.
Each Android application is decompiled and analyzed at the class level
to preserve behavioral context while respecting model context-window limits.
Seven open-source LLMs are evaluated under four prompt configurations
in two stages.

First, all model--prompt combinations are evaluated on the manually
annotated MCL dataset. Detection and localization are assessed against
class- and method-level ground truth, respectively. Explanations are
analyzed to examine decision patterns, data leakage is compared with
FlowDroid \cite{arzt2014flowdroid}, and tactics and techniques are assessed against the MITRE
ATT\&CK Mobile framework \cite{mitre_attack_mobile}. Then, the best-performing
configuration is selected, and its outputs are further examined by
four security researchers to identify recurring failure modes. In the second stage, the selected configuration is applied to the
larger AndroZoo dataset \cite{allix2016androzoo}. Class-level predictions are aggregated into
APK-level decisions to assess generalization beyond the manually
annotated benchmark.

\subsection{Dataset}
Two datasets are used. The MCL dataset~\cite{ipek2026explainable}
contains 105 malware samples from seven variants, with manual class- and method-level annotations as ground truth for detection and localization. The second dataset, constructed from AndroZoo~\cite{allix2016androzoo}, consists of three subsets. The first includes 1{,}000 malware samples from 100 families (10 per family), spanning compilation years (dex\_date) 2008--2016. The second includes 1{,}000 malware samples from compilation years 2014--2023 to assess temporal performance. The third contains 2{,}000 benign applications selected via reservoir
sampling to preserve their temporal distribution. 
Applications with no VirusTotal detections are labeled as benign. Malware families are identified using Euphony~\cite{euphony}.

\subsection{Model Selection}
\label{subsec:model-selection}
\color{black}

The evaluated models are classified into three
categories: \textit{i)} security-specific, \textit{ii)}
code-oriented, and \textit{iii)} general-purpose models, as
summarized in Table~\ref{tab:model-selection}. Models were
selected for their training scope, reported effectiveness
in malware-related tasks, and findings from previous
studies~\cite{yuan2023evaluating,liu2024review,wang2025unique}.
This selection helps assess how model
specialization and scale affect malware detection performance
and computational efficiency.

\textit{Security-specific models} include
Lily-Cybersecurity-7B~\cite{Lily_Cybersecurity_7B},
fine-tuned on cybersecurity data, and
WhiteRabbitNeo-v1.1-33B~\cite{WhiteRabbitNeo2025},
designed for offensive and defensive security tasks.
\textit{Code-oriented models} include StarChat-Beta,
selected for its code understanding capabilities and
reported effectiveness in Android malware
analysis~\cite{Tunstall2023starchat-alpha,he2025benchmarking},
and CodeLlama-Instruct-7B~\cite{roziere2023codellama},
a lightweight option for assessing code specialization
in malware detection~\cite{Poster}.
\textit{General-purpose models} include
Meta-Llama-3-70B, selected for its code reasoning
capabilities and the reported advantages of larger
models in security tasks~
\cite{Poster,zahan2025leveraginglargelanguagemodels},
DeepSeek-LLM-67B for its strong code benchmark
performance~\cite{deepseekllm2024}, and Vicuna-v1-7B
for its reported defect detection
capabilities~\cite{chen2023diversevul}.

\color{black}

\begin{table}[ht!]
\centering
\caption{Evaluated LLMs}
\label{tab:model-selection}

\renewcommand{\arraystretch}{0.85}

\resizebox{.9\columnwidth}{!}{%
\begin{tabular}{llll}
\hline
\textbf{References} & \textbf{Model} & \textbf{Domain} & \textbf{Parameters} \\
\hline
\cite{Lily_Cybersecurity_7B} & Lily-Cybersecurity & Cybersecurity & 7B \\
\cite{WhiteRabbitNeo2025} & WhiteRabbitNeo-v1.1-33B & Cybersecurity & 33B \\
\cite{Tunstall2023starchat-alpha} & StarChat-Beta & Code & 15.5B \\
\cite{roziere2023codellama} & CodeLlama-Instruct-7B & Code & 7B \\
\cite{grattafiori2024llama3} & Meta-Llama-3-70B & General & 70B \\
\cite{deepseekllm2024} & DeepSeek-LLM-67B & General & 67B \\
\cite{FastChat2025} & Vicuna-v1-7B & General & 7B \\
\hline
\end{tabular}%
}
\vspace{-2mm}
\end{table}

\subsection{Prompt Design}
\label{subsec:prompt-design}

We designed four zero-shot prompt variants to investigate the effects of domain knowledge and structured reasoning instructions on malware detection and explanation quality. The four variants represent all combinations of
two prompting components: MITRE ATT\&CK for Mobile \cite{mitre_attack_mobile}  for Android tactic descriptions and Chain-of-Thought (CoT) prompting instructions. This yields four variants: \textit{P-Standard} (neither component), \textit{P-Description} (tactic descriptions only), \textit{P-CoT} (CoT instructions only), and \textit{P-Hybrid} (both components). We adopt zero-shot prompting to avoid the context overhead of few-shot demonstrations, which have been shown to underperform zero-shot prompting in some settings~\cite{reynolds2021promptprogramminglargelanguage}. 

All variants share the same base prompt, which assigns the model the role of an Android malware analyst and provides a decompiled Java class as input. Classes exceeding the model's context window are divided into sections and analyzed through separate requests. All variants use the same JSON output schema to report malware classification, malicious code localization,
supporting evidence, data leakage, and MITRE ATT\&CK for Mobile \cite{mitre_attack_mobile}  tactic mapping.

The \textit{P-Description} variant supplements the base prompt with tactic identifiers, names, and brief descriptions from MITRE ATT\&CK for Mobile \cite{mitre_attack_mobile}  for Android. The \textit{P-CoT} variant adds a seven-step analysis procedure introduced by the zero-shot CoT instruction ``Let's think step by step''~\cite{kojima2023largelanguagemodelszeroshot}. The procedure guides the model through code analysis, including API calls, permissions, and suspicious behaviors (e.g., dynamic execution and data exfiltration), followed by data leakage assessment, MITRE ATT\&CK for Mobile \cite{mitre_attack_mobile}  mapping, and classification. The \textit{P-Hybrid} variant combines both components. To support reproducibility, we release the prompt templates and evaluation scripts used in this study \footnote{\url{https://github.com/WiseLabX/MalMIRAGE}}.

\section{Research Questions and Evaluation}
\label{sec:evaluation}

We investigate the following five research questions:

\begin{description}
    \item[RQ1:] How do prompting strategies and model scale affect class-level Android malware detection performance?

    \item[RQ2:] How do LLMs justify their classifications, and what are the main sources of incorrect predictions?

    \item[RQ3:] How accurately can LLMs localize malicious methods?

    \item[RQ4:] How consistent are LLM-reported data leaks with FlowDroid findings?

    \item[RQ5:] How accurately do LLMs map identified malicious behaviors to MITRE ATT\&CK for Mobile \cite{mitre_attack_mobile}?
\end{description}

To address these questions, we use the following
evaluation criteria.

\paragraph{Class-Level Detection (RQ1)}
Class-level predictions are evaluated against the MCL dataset using accuracy, precision, recall, false positive rate (FPR), and F1. Each class is assigned one of three labels: benign, suspicious, or malicious.

\paragraph{Decision Explanations and Prediction Errors (RQ2)}
We analyze the distribution of predicted labels across ground-truth classes, prompting strategies, and malware families. We group malware families by their total class count
to examine differences in model predictions. Four security researchers manually examine the explanations to identify supporting code evidence and the main causes of incorrect predictions.

\paragraph{Malicious Code Localization (RQ3)}
We assess method-level localization against manual annotations. Three matching criteria are applied sequentially: (i) exact method-name matching, (ii) substring matching between the normalized reported code snippet and the ground-truth method body, and (iii) convergence matching using partial method-name similarity. Each criterion applies only if the previous one fails.

Since models may report partial method identifiers, particularly in decompiled code, we use convergence matching for such references. It compares normalized method names with tokens extracted from the model output using two sequential checks. All strings are converted to lowercase and normalized to alphanumeric characters. First, token containment
identifies a match when either string contains the other, provided the shorter string has at least four characters. If this fails, a match is identified when the longest common contiguous substring is at least six characters.
Generic code tokens are excluded.

We report recall and precision at three cumulative levels:
\emph{Exact} (exact matches only),
\emph{+Snippet} (exact and snippet matches), and
\emph{+Conv.} (all three matching criteria). Unmatched methods are categorized as mismatch
(incorrect method), placeholder (descriptive text
instead of a method), or \texttt{NONE} (no method reported). 

\paragraph{Data Leakage Assessment (RQ4)}
We compare LLM-reported data leakage with FlowDroid
source--sink findings by mapping both outputs to common behavioral categories. FlowDroid \cite{arzt2014flowdroid} source and sink APIs are mapped to seven source and five sink categories, respectively as shown in Table~\ref{tab:leak_categories}. LLM describes each leak in natural language through two fields: Leaked Data (what is exposed) and Leak Method (how it is exposed). Leaked Data is mapped to source categories, and Leak Method to sink categories.  Precision, recall, and F1 are computed from aggregated counts across applications.

\begin{table}[ht!]
\centering
\caption{Source and sink categories used for data leakage evaluation}
\label{tab:leak_categories}

\renewcommand{\arraystretch}{0.85}

\resizebox{\columnwidth}{!}{%
\begin{tabular}{cll}
\hline
\textbf{Role} & \textbf{Category} & \textbf{Example APIs} \\
\hline

\multirow{7}{*}{Source}
& Device ID & TelephonyManager.getDeviceId \\
& Location & LocationManager.getLastKnownLocation\\
& Installed apps & PackageManager.getInstalledPackages \\
& Locale & Locale.getCountry \\
& Content provider & ContentResolver.query \\
& Network input & HttpResponse.getEntity \\
& UI input & Activity.findViewById \\

\hline

\multirow{5}{*}{Sink}
& SMS & SmsManager.sendTextMessage \\
& Network output & URLConnection.getOutputStream\\
& ICC & Context.sendBroadcast \\
& Local storage & FileOutputStream.write \\
& Logging & Log.d\\

\hline
\end{tabular}%
}
\vspace{-1mm}
\end{table}

\paragraph{MITRE ATT\&CK for Mobile Alignment (RQ5)}
We construct a reference mapping from MobSF \cite{mobsf} findings to MITRE ATT\&CK for Mobile \cite{mitre_attack_mobile}. One researcher initially maps each MobSF \cite{mobsf} rule to a  technique and tactic. The other researchers independently review the mappings, and disagreements are resolved by consensus. The resulting reference is fixed before model evaluation.

We evaluate the model outputs using five metrics: \emph{tactic agreement} with the reference, \emph{technique validity} under the matched tactic, and \emph{tactic explanation consistency} for tactic-matched cases. We also measure \emph{cross-tactic explanation agreement}, which measures explanation agreement with reference behavior when tactics differ, and \emph{tactic-independent explanation agreement}, which measures explanation agreement with reference behavior regardless of tactic agreement. We further calculate the hallucination ratio as the proportion of reported tactic labels absent from the official ATT\&CK for Mobile matrix.

\paragraph{APK-level Evaluation} For the large-scale AndroZoo \cite{allix2016androzoo}\ evaluation, we aggregate class-level predictions from the selected model--prompt configuration into an APK-level risk ratio, defined as the proportion labeled malicious or suspicious: 

\begin{equation}
\label{eq:riskratio}
r =
\frac{n_{\mathrm{mal}} + n_{\mathrm{susp}}}
     {n_{\mathrm{mal}} + n_{\mathrm{susp}}
      + n_{\mathrm{benign}}},
\end{equation}

where $n_{\mathrm{mal}}$, $n_{\mathrm{susp}}$, and
$n_{\mathrm{benign}}$ represent the numbers of classes predicted as malicious, suspicious, and benign, respectively. Classes without valid predictions are excluded. Of the 4{,}000 APKs, 3{,}939 have at least one valid class prediction and are included in the evaluation; the remaining 61 are excluded.

An APK is classified as malicious when $r \geq \tau$ and benign otherwise. To avoid test-set bias, we use a stratified 20\% calibration set (790 APKs), sampled across benign applications, malware families, and compilation years, and an 80\% test set (3,149 APKs). The threshold is selected on the calibration set by maximizing F1 over $\tau \in [0,1]$ in steps of 0.01 (accuracy as the tie-breaker). APK-level accuracy, precision, recall, and F1 are then reported on the test set.

\section{Experimental Results}
\label{sec:expresults}
We present the results for RQ1--RQ5 on the annotated
MCL dataset, then APK-level detection results
on AndroZoo \cite{allix2016androzoo}.

\subsection{RQ1: Class-Level Malware Detection}

\paragraph{Detection Performance}
Tables~\ref{tab:overall_metrics} and
\ref{tab:model_performance} present the classification
results for all model--prompt combinations and the
corresponding model averages. Meta-Llama-3-70B achieves
the highest average F1 (75.29\%) and remains relatively
stable across prompts. However, performance does not
consistently increase with model size. Despite its
67B parameters, DeepSeek-LLM-67B achieves an average F1
of 47.50\%, below several smaller models.

\begin{table}[t!]
\centering
\caption{Class-level detection performance across models and prompts}
\label{tab:overall_metrics}

\renewcommand{\arraystretch}{0.88}

\resizebox{\columnwidth}{!}{%
\begin{tabular}{llrrrrr}
\hline
\textbf{Model} & \textbf{Prompt} &
\textbf{Acc. (\%)} & \textbf{Prec. (\%)} &
\textbf{Rec. (\%)} & \textbf{FPR (\%)} & \textbf{F1 (\%)} \\
\hline

\multirow{4}{*}{Meta-Llama-3-70B}
& P-Standard    & 88.1 & 68.7 & 82.9 & 10.4 & 75.1 \\
& P-Description & 86.0 & 62.8 & 86.6 & 14.2 & 72.8 \\
& P-CoT         & 88.9 & 70.5 & 83.3 & 9.6  & 76.4 \\
& P-Hybrid      & 89.2 & 71.8 & 82.7 & 9.0  & 76.9 \\
\hline

\multirow{4}{*}{WhiteRabbitNeo-v1.1-33B}
& P-Standard    & 59.6 & 34.3 & 95.2 & 50.2 & 50.5 \\
& P-Description & 54.9 & 31.9 & 95.6 & 56.3 & 47.8 \\
& P-CoT         & 81.7 & 55.8 & 74.2 & 16.3 & 63.7 \\
& P-Hybrid      & 82.9 & 59.2 & 67.4 & 12.9 & 63.1 \\
\hline

\multirow{4}{*}{StarChat-Beta}
& P-Standard    & 69.8 & 41.4 & 95.1 & 37.2 & 57.7 \\
& P-Description & 61.9 & 36.1 & 98.5 & 48.2 & 52.8 \\
& P-CoT         & 76.6 & 47.8 & 89.3 & 26.9 & 62.2 \\
& P-Hybrid      & 73.2 & 44.4 & 95.4 & 33.0 & 60.6 \\
\hline

\multirow{4}{*}{Lily-Cybersecurity}
& P-Standard    & 66.8 & 37.8 & 82.6 & 37.5 & 51.8 \\
& P-Description & 67.3 & 38.3 & 83.4 & 37.1 & 52.5 \\
& P-CoT         & 77.0 & 47.8 & 67.5 & 20.3 & 56.0 \\
& P-Hybrid      & 75.6 & 45.6 & 67.7 & 22.3 & 54.5 \\
\hline

\multirow{4}{*}{DeepSeek-LLM-67B}
& P-Standard    & 42.9 & 27.4 & 99.5 & 72.8 & 43.0 \\
& P-Description & 44.9 & 28.2 & 99.7 & 70.2 & 43.9 \\
& P-CoT         & 59.5 & 34.2 & 94.7 & 50.3 & 50.3 \\
& P-Hybrid      & 63.4 & 36.6 & 94.6 & 45.2 & 52.8 \\
\hline

\multirow{4}{*}{Vicuna-v1-7B}
& P-Standard    & 75.8 & 14.6 & 12.6 & 13.0 & 13.5 \\
& P-Description & 79.5 & 30.9 & 16.6 & 7.6  & 21.6 \\
& P-CoT         & 78.0 & 37.8 & 3.8  & 1.7  & 6.9 \\
& P-Hybrid      & 79.2 & 40.6 & 13.3 & 4.7  & 20.0 \\
\hline

\multirow{4}{*}{CodeLlama-Instruct-7B}
& P-Standard    & 22.0 & 21.7 & 99.9 & 99.5 & 35.7 \\
& P-Description & 17.8 & 17.8 & 100.0 & 100.0 & 30.2 \\
& P-CoT         & 22.9 & 21.9 & 99.8 & 98.3 & 35.9 \\
& P-Hybrid      & 24.5 & 24.4 & 99.9 & 99.8 & 39.2 \\
\hline

\end{tabular}%
}
\vspace{-2mm}
\end{table}

Several models exhibit imbalanced predictions.
CodeLlama-7B and DeepSeek-67B show high recall but low precision, indicating a positive prediction bias. In contrast, Vicuna-v1-7B achieves only 11.58\% average recall, missing most malicious classes.

\begin{table}[ht!]
\centering
\caption{Average class-level detection performance by model (suspicious treated as malicious)}
\label{tab:model_performance}

\renewcommand{\arraystretch}{0.90}

\resizebox{.98\columnwidth}{!}{%
\begin{tabular}{lcccc}
\hline
\textbf{Model} &
\textbf{Accuracy (\%)} &
\textbf{Precision (\%)} &
\textbf{Recall (\%)} &
\textbf{F1-score (\%)} \\
\hline

Meta-Llama-3-70B
& 88.05 & 68.45 & 83.87 & 75.29 \\

WhiteRabbitNeo-v1.1-33B
& 69.76 & 45.31 & 83.10 & 56.26 \\

StarChat-Beta
& 70.36 & 42.41 & 94.58 & 58.33 \\

Lily-Cybersecurity
& 71.68 & 42.38 & 75.29 & 53.71 \\

DeepSeek-LLM-67B
& 52.67 & 31.61 & 97.13 & 47.50 \\

Vicuna-v1-7B
& 78.12 & 30.97 & 11.58 & 15.50 \\

CodeLlama-Instruct-7B
& 21.80 & 21.44 & 99.91 & 35.24 \\

\hline
\end{tabular}%
}
\vspace{-4mm}
\end{table}

\paragraph{Effect of Prompt Design}
Table~\ref{tab:prompt_performance} summarizes performance averaged across models. P-Hybrid achieves the highest average F1 (52.44\%) and accuracy (69.71\%), followed by P-CoT. Both prompts improve average precision relative to P-Standard and P-Description, but at the
cost of lower recall.

The effect varies across models. For example,
WhiteRabbitNeo-v1.1-33B shows a substantial F1 improvement with P-CoT and P-Hybrid, whereas Meta-Llama-3-70B remains relatively stable across prompts. The imbalanced predictions of the two 7B models persist regardless of prompting strategy.

\begin{table}[ht!]
\centering
\caption{Average class-level detection performance by prompt}
\label{tab:prompt_performance}

\renewcommand{\arraystretch}{0.85}

\resizebox{.95\columnwidth}{!}{%
\begin{tabular}{lcccc}
\hline
\textbf{Prompt} &
\textbf{Accuracy (\%)} &
\textbf{Precision (\%)} &
\textbf{Recall (\%)} &
\textbf{F1-score (\%)} \\
\hline

P-Standard    & 60.71 & 35.13 & 81.11 & 46.76 \\
P-Description & 58.90 & 35.14 & 82.91 & 45.94 \\
P-CoT         & 69.23 & 45.11 & 73.23 & 50.20 \\
P-Hybrid      & 69.71 & 46.09 & 74.43 & 52.44 \\
\hline
\end{tabular}%
}
\end{table}

\noindent\textbf{Finding RQ1:}
Class-level detection performance varies substantially across models, and model size alone does not explain these differences. Meta-Llama-3-70B achieves the highest average F1. CoT-based prompts achieve higher average F1, with P-Hybrid obtaining the highest score. However, the effect of prompt design is model-dependent.

\subsection{RQ2: Decision Explanations and Prediction Errors}
\label{sec:rq2}

We examine the classification decisions of Meta-Llama-3-70B across four prompting strategies, supported by manual assessment from four security researchers.

\begin{table}[ht!]
  \centering
  \caption{Class-level predictions of Meta-Llama-3-70B across prompts}
  \label{tab:rq2_confusion}

  \renewcommand{\arraystretch}{0.80}

  \resizebox{.95\columnwidth}{!}{%
  \begin{tabular}{llccc}
  \hline
  \textbf{Prompt} & \textbf{True class} &
  \textbf{Malicious (\%)} &
  \textbf{Suspicious (\%)} &
  \textbf{Benign (\%)} \\
  \hline

  \multirow{2}{*}{P-Standard}
  & Malicious & 32.5 & 50.4 & 17.1 \\
  & Benign    & 1.1  & 9.4  & 89.6 \\
  \hline

  \multirow{2}{*}{P-Description}
  & Malicious & 40.0 & 46.7 & 13.4 \\
  & Benign    & 1.6  & 12.5 & 85.8 \\
  \hline

  \multirow{2}{*}{P-CoT}
  & Malicious & 29.6 & 53.7 & 16.7 \\
  & Benign    & 0.7  & 8.9  & 90.4 \\
  \hline

  \multirow{2}{*}{P-Hybrid}
  & Malicious & 36.8 & 45.9 & 17.3 \\
  & Benign    & 1.2  & 7.8  & 91.0 \\
  \hline

  \end{tabular}%
  }
  \vspace{-4mm}
  \end{table}

Table~\ref{tab:rq2_confusion} shows that the model frequently assigns the suspicious label across prompts.
Manual analysis of the explanations reveals a distinction in the evidence used to justify malicious and suspicious predictions. Malicious classifications generally refer to observed
behaviors, including the collection and transmission of sensitive information (e.g., IMEI, IMSI, and location data), executable
downloads, dynamic code loading, and SMS-related operations. In contrast, suspicious classifications typically rely on potentially
risky functionality, such as \texttt{WebView} usage, event handling via \texttt{BroadcastReceiver}, accessibility services, or persistent background execution, without establishing that these
capabilities are used to perform malicious actions. This tendency also appears in false positives, where benign Android framework and support-library classes are labeled as suspicious based on
functionality that could be misused.

We examine how often explanations refer to code evidence. An explanation contains a code reference if it includes a code identifier (e.g., \texttt{getDeviceId}) or a qualified method call (e.g., \texttt{Log.d()}).
Across prompts, only 26.7\% (P-Hybrid) to 29.5\% (P-Description) of explanations contain such references. Others describe behavior in natural language (e.g., ``sends the device identifier to a remote server'') without naming the code element. Code references are more frequent in suspicious explanations (30.9--34.4\%) than in malicious ones (16.0--19.6\%). This supports the distinction above: suspicious explanations name the component that raises concern, while malicious explanations describe the behavior itself.

\paragraph{Family-level differences}

Table \ref{tab:rq2_confusion_family_all} shows family characteristics and label distributions, grouping malware families as small, medium, or large based on class count. Small and medium families generally have more malicious predictions, whereas the large Spy/Agent and AdWare/Apofer families are predominantly labeled as suspicious.

Banker/Gepew differs from the other large families. Manual inspection shows that its malicious functionality is concentrated in a limited part of the application, with individual classes often containing both sensitive operations and subsequent malicious actions. In contrast, Spy/Agent and AdWare/Apofer distribute malicious functionality across multiple packages and components, leaving individual
classes with only partial behavioral evidence.

\paragraph{Effect of Prompt Design}

Tables~\ref{tab:rq2_confusion} and
\ref{tab:rq2_confusion_family_all} show that
P-Description and P-Hybrid assign the malicious
label to true malicious classes more frequently
than P-Standard and P-CoT. Conversely, P-CoT
produces the highest proportion of suspicious
predictions among true malicious classes.

Manual analysis indicates that P-CoT more frequently retains the suspicious label when reflection, inter-component communication,
or network operations do not establish a clear malicious data flow. The additional ATT\&CK tactic descriptions in P-Description may contribute to more direct malicious classifications, while P-Hybrid combines domain information with structured reasoning.

Despite these differences, family-level patterns remain largely consistent. Dropper/Wapnor is classified as malicious across prompts, whereas Spy/Agent and AdWare/Apofer predominantly receive suspicious predictions. The model's explanations also vary little across prompts. Suspicious explanations use uncertain terms such as \textit{may} or \textit{could} (80.4\%--82.4\%), whereas malicious explanations more often describe performed actions, such as \textit{sends} or \textit{collects} (57.2\%--60.5\%). Across prompts, the share of explanations naming a code element varies by less than 4\%.

\begin{table}[ht!]
\centering
\caption{Class-level prediction distributions of Meta-Llama-3-70B
by malware family across prompts}
\label{tab:rq2_confusion_family_all}

\renewcommand{\arraystretch}{0.85}

\resizebox{\columnwidth}{!}{%
\begin{tabular}{llclrrr}
\hline
\textbf{Size} &
\textbf{Family} &
\makecell{\textbf{Malicious}\\\textbf{classes (\%)}} &
\textbf{Prompt} &
\textbf{Malicious} &
\textbf{Suspicious} &
\textbf{Benign} \\
\hline

\multirow{8}{*}{\rotatebox[origin=c]{90}{Small ($<15$)}}
& \multirow{4}{*}{Dropper/Wapnor} & \multirow{4}{*}{33.3}
& P-Standard    & 100.0 & 0.0 & 0.0 \\
& & & P-Description & 100.0 & 0.0 & 0.0 \\
& & & P-CoT         & 100.0 & 0.0 & 0.0 \\
& & & P-Hybrid      & 100.0 & 0.0 & 0.0 \\
\cline{2-7}

& \multirow{4}{*}{SMS/FakeInst} & \multirow{4}{*}{43.3}
& P-Standard    & 41.0 & 46.2 & 12.8 \\
& & & P-Description & 55.1 & 33.3 & 11.5 \\
& & & P-CoT         & 47.4 & 32.1 & 20.5 \\
& & & P-Hybrid      & 46.2 & 35.9 & 17.9 \\
\hline

\multirow{8}{*}{\rotatebox[origin=c]{90}{Medium ($15$--$50$)}}
& \multirow{4}{*}{SMS/Agent} & \multirow{4}{*}{46.0}
& P-Standard    & 45.6 & 47.2 & 7.2 \\
& & & P-Description & 55.2 & 43.2 & 1.6 \\
& & & P-CoT         & 40.8 & 56.0 & 3.2 \\
& & & P-Hybrid      & 51.2 & 44.8 & 4.0 \\
\cline{2-7}

& \multirow{4}{*}{SMS/Opfake} & \multirow{4}{*}{57.3}
& P-Standard    & 54.1 & 41.1 & 4.8 \\
& & & P-Description & 61.2 & 34.4 & 4.3 \\
& & & P-CoT         & 49.3 & 45.9 & 4.8 \\
& & & P-Hybrid      & 56.9 & 37.3 & 5.7 \\
\hline

\multirow{12}{*}{\rotatebox[origin=c]{90}{Large ($>50$)}}
& \multirow{4}{*}{Spy/Agent} & \multirow{4}{*}{10.2}
& P-Standard    & 14.9 & 54.5 & 30.6 \\
& & & P-Description & 22.3 & 61.2 & 16.5 \\
& & & P-CoT         & 11.6 & 62.8 & 25.6 \\
& & & P-Hybrid      & 18.2 & 62.0 & 19.8 \\
\cline{2-7}

& \multirow{4}{*}{Banker/Gepew} & \multirow{4}{*}{9.8}
& P-Standard    & 63.8 & 24.3 & 11.9 \\
& & & P-Description & 70.3 & 21.1 & 8.6 \\
& & & P-CoT         & 62.7 & 27.6 & 9.7 \\
& & & P-Hybrid      & 66.5 & 20.5 & 13.0 \\
\cline{2-7}

& \multirow{4}{*}{AdWare/Apofer} & \multirow{4}{*}{26.5}
& P-Standard    & 14.7 & 62.3 & 22.9 \\
& & & P-Description & 21.6 & 58.6 & 19.8 \\
& & & P-CoT         & 11.2 & 65.4 & 23.4 \\
& & & P-Hybrid      & 19.8 & 55.3 & 24.8 \\
\hline

\end{tabular}%
}
\end{table}

\paragraph{Failure modes}

Manual inspection identifies three recurring patterns across the prompt configurations.

First, benign Android framework and support-library classes are sometimes classified based on their potential misuse rather than their observed behavior. Under P-Description, \texttt{android.support} classes account for 14.2\% of suspicious false positives, compared with 1.9\%--6.7\% under the other prompts. None of these classes is labeled as malicious.

Second, obfuscated classes are often labeled as suspicious even without explicit evidence of malicious activity. Among classes predicted as malicious or suspicious, 79.9\%--90.0\% of obfuscated classes receive the suspicious label, compared with 54.9\%--61.5\% of non-obfuscated classes. Obfuscated classes also account for 41.9\%--52.9\% of suspicious false positives across prompts. Obfuscation reduces the semantic information available from class names and code structure, which may contribute to more generic explanations.

Third, the model often assigns risk based on potentially risky functionality without identifying a completed malicious action. Components such as \texttt{WebView}, \texttt{BroadcastReceiver}, \texttt{PendingIntent}, reflection, and generic network communication are treated as suspicious even when no malicious data flow or exploitation is observed.

\noindent\textbf{Finding RQ2:} Meta-Llama-3-70B generally assigns malicious labels when explicit behavioral evidence is available, whereas suspicious predictions
often reflect potentially risky functionality or incomplete evidence. Classification patterns also vary with the distribution of
malicious functionality across application components. Although prompt design influences label assignment, family-level patterns remain largely consistent, and explicit code references remain limited.

\subsection{RQ3: Malicious Code Localization}
\label{sec:rq3}

We evaluate method-level localization across
3,170 annotated malicious methods from 105 APKs. 

\paragraph{Overall localization performance}

Method localization remains limited across prompts as shown in Table~\ref{tab:overall-localization}. P-Description achieves the best localization (25.1\%), while exact method-name matching reaches up to 13.3\%.
Adding snippet-based matching improves localization by $\approx$8--10 percentage points, while convergence matching adds less than 2 points.

Overall, 74.9\%--78.6\% of annotated malicious methods remain unlocalized. The dominant failure cases are missing targets
(\texttt{NONE}, 38.4\%--43.2\%) and incorrect method identification
(mismatch, 34.3\%--38.3\%).

Another limitation arises when classes contain multiple annotated malicious methods. The model typically reports only one target
per malicious class. Among classes containing at least two malicious methods, two or more are successfully localized in only
7\%--9\% of cases across the prompts. Yet 73.3\%--75.5\% of reported methods are correct (Table~\ref{tab:overall-localization}). One possible explanation for this limited coverage is that the annotations encompass not only methods directly performing malicious operations but also supporting methods that prepare or facilitate these operations. The model appears to prioritize methods that directly exhibit malicious behavior, potentially overlooking helper methods that contribute indirectly to the malicious functionality.


\begin{table}[ht!]
\centering
\caption{Method-level localization across matching criteria}
\label{tab:overall-localization}
\renewcommand{\arraystretch}{0.70}
\resizebox{.9\columnwidth}{!}{%
\begin{tabular}{l ccc | ccc}
\toprule
& \multicolumn{3}{c}{Recall (\%)}
& \multicolumn{3}{c}{Precision (\%)} \\
\cmidrule(lr){2-4}
\cmidrule(lr){5-7}

Prompt
& \textbf{Exact} & \textbf{+Snippet} & \textbf{+Conv.}
& \textbf{Exact} & \textbf{+Snippet} & \textbf{+Conv.} \\
\midrule

P-Standard
& 11.5 & 21.8 & 23.3
& 40.6 & 72.7 & 75.1 \\

P-Description
& \textbf{13.3} & \textbf{23.3} & \textbf{25.1}
& 43.3 & \textbf{72.9} & 75.4 \\

P-CoT
& 11.4 & 19.5 & 21.4
& 42.2 & 71.6 & \textbf{75.5} \\

P-Hybrid
& 12.6 & 20.8 & 22.5
& \textbf{43.5} & 71.2 & 73.3 \\

\bottomrule
\end{tabular}%
}
\end{table}

Another failure mode involves placeholder outputs instead of concrete code references. In these cases, the model reproduces descriptive text from the response schema, such as ``the part of the class that is malicious or suspicious,'' rather than identifying code. Although uncommon, placeholder rates range from 0.22\% under P-Description to 1.04\% under P-CoT.

\paragraph{Family-Level Differences}

Localization performance varies across malware families as shown in Table~\ref{tab:by-family}. The smaller SMS-oriented families and Dropper/Wapnor families generally achieve higher localization, whereas the larger Banker/Gepew, Spy/Agent and AdWare/Apofer families show substantially lower performance. Manual analysis suggests this difference is associated with application structure. Malicious functionality in smaller families is concentrated in fewer methods, whereas larger applications often distribute relevant behavior across multiple components, making individual malicious methods harder to identify.

\begin{table}[ht!]
\centering
\caption{Method-level localization by malware family using cumulative
matching (Exact $+$ Snippet $+$ Convergence)}
\label{tab:by-family}

\renewcommand{\arraystretch}{0.95}

\resizebox{\columnwidth}{!}{%
\begin{tabular}{lccccc}
\hline
\textbf{Family} &
\textbf{Mal. Class Ratio} &
\textbf{P-Standard} &
\textbf{P-Description} &
\textbf{P-CoT} &
\textbf{P-Hybrid} \\
\hline
Dropper/Wapnor & 33.3 & \textbf{50.0} & 40.0 & 40.0 & 43.3 \\
SMS/FakeInst & 43.3 & 36.3 & 35.5 & 33.9 & \textbf{38.7} \\
SMS/Agent & 46.0 & 30.0 & \textbf{40.0} & 32.9 & 38.1 \\
SMS/Opfake & 57.3 & 48.1 & \textbf{52.9} & 47.7 & 48.7 \\
Spy/Agent & 10.2  & 6.6 & \textbf{11.6} & 5.5 & 4.2 \\
Banker/Gepew & 9.8 & \textbf{26.2} & 23.5 & 21.2 & 22.6 \\
AdWare/Apofer & 26.5 & 19.3 & \textbf{20.6} & 17.6 & 18.4 \\
\hline
\end{tabular}%
}
\end{table}

\paragraph{Prompt-level differences}

Differences across prompts are smaller than variation across malware families. P-Description achieves the highest localization rate, whereas P-CoT has the lowest rate and highest placeholder frequency. P-Hybrid produces a relatively low \texttt{NONE} rate but the highest mismatch rate (38.3\%), indicating that it more frequently identifies methods not matching the annotated targets.

\noindent\textbf{Finding RQ3:} Method-level localization remains limited, primarily due to missing or incorrect method targets and the tendency to report only one method in classes containing multiple malicious methods. Localization also varies considerably across malware families, while changes in prompt design produce comparatively smaller differences.

\subsection{RQ4: Data Leakage Assessment}

LLM-reported leaked data and leak methods are compared with FlowDroid \cite{arzt2014flowdroid} sources and sinks, respectively. Sources and sinks are evaluated separately, not as pairs.

\subsubsection{Source- and Sink-Level Matching}

Table~\ref{tab:rq4_matching} summarizes the results. Overall, sink-level matching is much higher (F1: 65.6\%–68.9\%) than source-level matching (34.6\%–37.2\%), with relatively small differences across prompts. The LLM tends to infer data leakage from structural indicators such as reflection, logging, dynamic invocation, and network communication, even when FlowDroid \cite{arzt2014flowdroid} does not identify a corresponding data flow. This behavior results in more reported leakage than FlowDroid, with the LLM reporting leakage in an average of 92 out of 105 applications across prompts, compared to 62 for FlowDroid.

At the source level, the LLM consistently identifies device identifiers and installed applications but tends to over-report both categories. In contrast, network and UI inputs are rarely identified. This suggests a difference in representation: the LLM tends to describe leaked data as sensitive user or device information, whereas FlowDroid \cite{arzt2014flowdroid} sources also include inputs from the network and UI.

At the sink level, SMS and network output show high recall across prompts. SMS achieves an F1 of 76.5\%--81.2\%, whereas network output shows substantially lower precision despite near-perfect recall, indicating frequent over-reporting. This suggests that the LLM may infer network leakage from code-level indicators of sensitive-data access and network functionality, even when FlowDroid \cite{arzt2014flowdroid} identifies no corresponding flow. Local storage also shows relatively consistent matching, with F1 ranging from 65.5\% to 72.0\%.

Prompt design mainly affects ICC and logging, with CoT-based prompts decreasing ICC recall but increasing logging recall. Despite these category-level differences, overall sink-level F1 remains similar across prompts (65.6\%--68.9\%).

\begin{table*}[ht!]
\centering
\caption{Source- and sink-level matching of LLM-reported data leakage
against FlowDroid findings}
\label{tab:rq4_matching}

\renewcommand{\arraystretch}{0.7}

\resizebox{.9\textwidth}{!}{%
\begin{tabular}{llcccc|cccc|cccc}
\hline
& &
\multicolumn{4}{c}{Recall (\%)}&
\multicolumn{4}{c}{Precision (\%)} &
\multicolumn{4}{c}{F1 (\%)} \\
\cline{3-14}

\textbf{Role} &
\textbf{Category} &
\textbf{P-Std.} & \textbf{P-Desc.} & \textbf{P-CoT} & \textbf{P-Hyb.} &
\textbf{P-Std.} & \textbf{P-Desc.} & \textbf{P-CoT} & \textbf{P-Hyb.} &
\textbf{P-Std.} & \textbf{P-Desc.} & \textbf{P-CoT} & \textbf{P-Hyb.} \\
\hline

Source & Device ID
& 100.0 & 100.0 & 100.0 & 100.0
& 27.0 & 26.7 & 28.9 & 27.6
& 42.5 & 42.1 & 44.9 & 43.2 \\

& Location
& 100.0 & 66.7 & 66.7 & 66.7
& 10.3 & 6.9 & 8.7 & 7.1
& 18.8 & 12.5 & 15.4 & 12.9 \\

& Installed apps
& 100.0 & 100.0 & 95.0 & 95.0
& 64.5 & 62.5 & 63.3 & 65.5
& 78.4 & 76.9 & 76.0 & 77.6 \\

& Locale
& 0.0 & 0.0 & 0.0 & 0.0
& 0.0 & 0.0 & 0.0 & 0.0
& 0.0 & 0.0 & 0.0 & 0.0 \\

& Content provider
& 64.3 & 67.9 & 64.3 & 64.3
& 48.6 & 41.3 & 58.1 & 50.0
& 55.4 & 51.4 & 61.0 & 56.3 \\

& Network input
& 8.3 & 4.2 & 8.3 & 10.4
& 40.0 & 33.3 & 44.4 & 55.6
& 13.8 & 7.4 & 14.0 & 17.5 \\

& UI input
& 9.8 & 7.3 & 4.9 & 9.8
& 17.4 & 13.6 & 8.3 & 16.7
& 12.5 & 9.5 & 6.2 & 12.3 \\
\hline

Sink & SMS
& 93.1 & 96.6 & 89.7 & 89.7
& 65.9 & 65.1 & 66.7 & 74.3
& 77.1 & 77.8 & 76.5 & 81.2 \\

& Network output
& 100.0 & 100.0 & 100.0 & 97.1
& 44.9 & 44.3 & 42.2 & 41.5
& 61.9 & 61.4 & 59.3 & 58.1 \\

& ICC
& 78.8 & 71.2 & 40.4 & 46.2
& 69.5 & 68.5 & 56.8 & 57.1
& 73.9 & 69.8 & 47.2 & 51.1 \\

& Local storage
& 76.3 & 66.1 & 66.1 & 71.2
& 68.2 & 65.0 & 65.0 & 63.6
& 72.0 & 65.5 & 65.5 & 67.2 \\

& Logging
& 31.8 & 22.7 & 79.5 & 70.5
& 41.2 & 41.7 & 50.7 & 48.4
& 35.9 & 29.4 & 61.9 & 57.4 \\
\hline

\textbf{Overall} & \textbf{Source}
& \textbf{42.9} & \textbf{41.2} & \textbf{40.6} & \textbf{42.4}
& \textbf{32.9} & \textbf{29.8} & \textbf{33.3} & \textbf{32.7}
& \textbf{37.2} & \textbf{34.6} & \textbf{36.6} & \textbf{36.9} \\

\textbf{Overall} & \textbf{Sink}
& \textbf{77.1} & \textbf{71.9} & \textbf{74.7} & \textbf{75.1}
& \textbf{62.3} & \textbf{61.7} & \textbf{58.5} & \textbf{58.6}
& \textbf{68.9} & \textbf{66.4} & \textbf{65.6} & \textbf{65.8} \\
\hline

\end{tabular}%
}
\vspace{-2mm}
\end{table*}

\subsubsection{Family-Level Differences}

Table~\ref{tab:rq4_family} shows that variation across malware families is more pronounced than variation across prompts. Banker/Gepew exhibits the strongest and most balanced matching, with source F1 ranging from 78.2\% to 81.4\% and sink F1 from  73.0\% to 82.0\%. In SMS/Agent, SMS/FakeInst, and Spy/Agent, sink-level matching is much higher than source-level matching. FlowDroid frequently identifies UI and network inputs  as sources, whereas the LLM reports sensitive data such as device identifiers. This suggests that the two approaches capture similar leakage channels but differ in how they represent leaked data. For SMS/Opfake and AdWare/Apofer, lower matching is mainly associated with applications where the LLM reports leakage but FlowDroid \cite{arzt2014flowdroid} identifies no corresponding path. These cases account for most sink-level false positives in both families. Dropper/Wapnor yields zero F1 across prompts because FlowDroid \cite{arzt2014flowdroid} provides no positive reference  cases for comparison.

\begin{table}[t]
\centering                            
\caption{F1 Against FlowDroid By Malware Family Across Prompts}
\label{tab:rq4_family}
\renewcommand{\arraystretch}{0.85}
\resizebox{\columnwidth}{!}{%
\begin{tabular}{l cccc | cccc}
\toprule
& \multicolumn{4}{c}{Source F1 (\%)}
& \multicolumn{4}{c}{Sink F1 (\%)} \\
\cmidrule(lr){2-5}
\cmidrule(lr){6-9}

Family
& \textbf{P-Std.} & \textbf{P-Desc.} & \textbf{P-CoT} & \textbf{P-Hyb.}
& \textbf{P-Std.} & \textbf{P-Desc.} & \textbf{P-CoT} & \textbf{P-Hyb.} \\
\midrule

Dropper/Wapnor
& 0.0 & 0.0 & 0.0 & 0.0
& 0.0 & 0.0 & 0.0 & 0.0 \\

SMS/FakeInst
& 0.0 & 4.3 & 5.9 & 5.3
& 81.4 & 72.5 & 65.0 & 70.7 \\

SMS/Agent
& 12.9 & 11.8 & 14.0 & 12.3
& 69.2 & 71.6 & 63.0 & 64.2 \\

SMS/Opfake
& 26.7 & 25.8 & 24.2 & 22.9
& 38.5 & 32.0 & 33.3 & 30.2 \\

Spy/Agent
& 6.3 & 3.2 & 0.0 & 0.0
& 65.9 & 75.3 & 78.7 & 73.7 \\

Banker/Gepew
& 81.4 & 80.0 & 78.2 & 81.1
& 82.0 & 73.0 & 79.1 & 79.4 \\

AdWare/Apofer
& 41.0 & 37.6 & 40.5 & 43.9
& 57.8 & 56.8 & 57.4 & 61.1 \\

\bottomrule
\end{tabular}
}
\vspace{-5mm}
\end{table}

\noindent\textbf{Finding RQ4:} LLM-reported leakage matches FlowDroid \cite{arzt2014flowdroid} more closely at the sink level than at the  source level. Most false positives occur when the LLM reports leakage but FlowDroid \cite{arzt2014flowdroid} identifies no corresponding flow, while prompt design has limited effect on overall 
matching.

\subsection{RQ5: MITRE ATT\&CK for Mobile Alignment}
\label{sec:rq5}

We evaluate the tactics, techniques, and behavioral explanations
reported by Meta-Llama-3-70B against the reference MITRE ATT\&CK for Mobile \cite{mitre_attack_mobile} 
mapping across 105 annotated applications. 

\subsubsection{Tactic-Level Agreement}

Providing ATT\&CK tactic definitions substantially improves tactic-level alignment as shown in Table~\ref{tab:mitre}. P-Description and P-Hybrid achieve tactic agreement rates of 21.9\% and 20.1\%, respectively, compared with 1.9\% for P-Standard and 1.4\% for P-CoT. The same prompts also eliminate invalid tactic labels: the hallucination ratio is 0\% for P-Description and P-Hybrid, whereas it reaches 79.7\% for P-Standard and 88.3\% for P-CoT.

\begin{figure*}[t]
  \centering
  \includegraphics[width=0.8\textwidth]{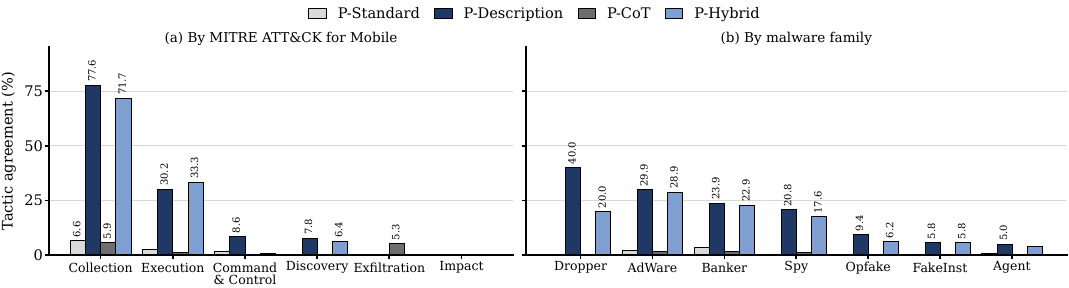}
  \caption{Tactic agreement across prompts (a) by ATT\&CK tactic and (b) by malware family}
  \label{fig:tactic}
\end{figure*}

Tactic-level agreement also varies substantially across tactics (Figure~\ref{fig:tactic}a). \textit{Collection} achieves the highest rates, reaching 77.6\% under P-Description and 71.7\% under P-Hybrid, followed by \textit{Execution} at 30.2\% and 33.3\%, respectively. Agreement for the remaining tactics is limited. Tactic-level agreement also varies across malware families (Figure~\ref{fig:tactic}b). AdWare/Apofer, Banker/Gepew, and Spy/Agent show higher agreement than the SMS-oriented families.

\subsubsection{Technique-Level Validity}

Correct tactic identification does not consistently extend to the
technique level. Among cases with a matching tactic, technique validity remains below 20\% for both P-Description and P-Hybrid (Table~\ref{tab:mitre}). The model therefore identifies the broader behavioral category more reliably than the corresponding ATT\&CK technique. P-Description and P-Hybrid provide ATT\&CK tactic definitions but not technique definitions, which may contribute to their lower technique-level validity.

Manual inspection reveals an additional limitation in the granularity of the generated mappings. The model frequently returns a single ATT\&CK mapping for a class containing behavior associated with multiple reference mappings. 

\subsubsection{Explanation-Level Alignment}

Explanation-level agreement shows a different pattern from formal
ATT\&CK alignment. Even when the reported tactic differs from the
reference, some explanations remain behaviorally consistent with the
reference behavior. Cross-tactic explanation agreement and
tactic-independent explanation agreement vary only modestly across
the four prompting strategies (Table~\ref{tab:mitre}),
in contrast to the larger prompt-level differences observed in
tactic agreement and hallucination.

Explanation-level agreement also varies across malware families. Under P-Description, SMS/FakeInst and SMS/Agent achieve cross-tactic explanation agreement rates of 24.5\% and 26.5\%, respectively, compared with 4.1\% for AdWare/Apofer and 6.8\% for Spy/Agent as shown in Table~\ref{tab:m5fam}. Thus, higher tactic-level agreement does not necessarily correspond to higher explanation-level agreement across malware families.

\textbf{Finding RQ5:} Providing ATT\&CK tactic definitions eliminates
tactic-label hallucinations and substantially improves tactic-level
agreement, but this improvement does not extend to technique-level
validity. Behavioral explanations retain some agreement with the
reference behavior even when the formal ATT\&CK mapping is incorrect.

\begin{table*}[t]
\centering
\caption{MITRE ATT\&CK for Mobile alignment across prompts}
\label{tab:mitre}

\scriptsize
\renewcommand{\arraystretch}{0.6}

\resizebox{0.7\textwidth}{!}{%
\begin{tabular}{lcccccc}
\toprule
\textbf{Prompt} &
\textbf{Tactic} &
\textbf{Technique} &
\textbf{Tactic exp.} &
\textbf{Cross-tactic} &
\textbf{Tactic-indep.} &
\textbf{Halluc.} \\
&
\textbf{agr.} &
\textbf{validity} &
\textbf{consistency} &
\textbf{exp. agr.} &
\textbf{exp. agr.} &
\\
\midrule

P-Standard
& 1.9 (16/860)
& 0.0 (0/16)
& 43.8 (7/16)
& 15.1 (86/571)
& 14.6 (86/587)
& 79.7 \\

P-Description
& 21.9 (188/860)
& 19.1 (36/188)
& 42.0 (79/188)
& 18.2 (72/395)
& 15.3 (89/583)
& 0.0 \\

P-CoT
& 1.4 (12/860)
& 25.0 (3/12)
& 41.7 (5/12)
& 15.5 (86/554)
& 15.2 (86/566)
& 88.3 \\

P-Hybrid
& 20.1 (173/860)
& 16.8 (29/173)
& 41.6 (72/173)
& 16.2 (62/383)
& 14.6 (81/556)
& 0.0 \\

\bottomrule
\end{tabular}%
}
\end{table*}

\begin{table}[ht!]
\centering
\caption{Mitre Attack Explanation Alignment by Malware Family under P-Description}
\label{tab:m5fam}

\renewcommand{\arraystretch}{0.95}

\resizebox{\columnwidth}{!}{%
\begin{tabular}{lll}
\hline
\textbf{Family} &
\textbf{Cross-tactic explanation agreement} &
\textbf{Tactic-independent explanation agreement} \\
\hline
Dropper/Wapnor & 0.0 (0/9) & 0.0 (0/15) \\
SMS/FakeInst & 24.5 (12/49) & 26.9 (14/52) \\
SMS/Agent & 26.5 (26/98) & 25.2 (26/103) \\
SMS/Opfake & 11.1 (2/18) & 9.5 (2/21) \\
Spy/Agent & 6.8 (3/44) & 6.5 (5/77) \\
Banker/Gepew & 25.2 (26/103) & 20.5 (31/151) \\
AdWare/Apofer & 4.1 (3/74) & 6.7 (11/164) \\

\hline
\end{tabular}%
}
\end{table}

\subsection{Large-Scale APK-Level Evaluation}
\label{sec:apk-detection}

\begin{figure}[ht!]
  \centering
  \includegraphics[width=0.7\linewidth]{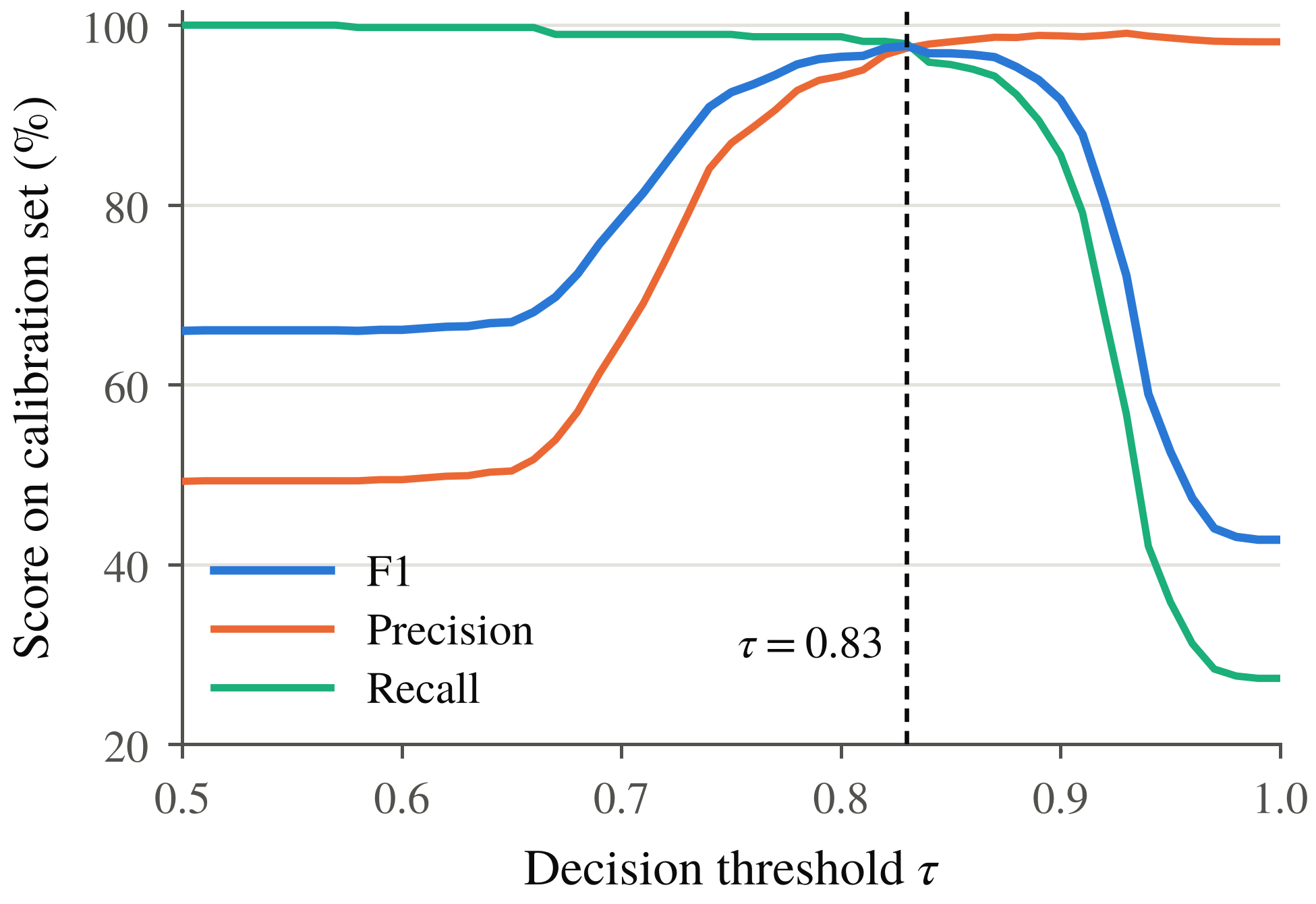}
  \caption{APK-level performance across decision thresholds. The dashed line marks the F1-optimal threshold, $\tau = 0.83$}
  \label{fig:metrics-threshold}
\end{figure}

We apply the best-performing class-level configuration, Meta-Llama-3-70B with P-Hybrid, to the larger AndroZoo \cite{allix2016androzoo} dataset using the APK-level aggregation defined in Section~\ref{sec:evaluation}. Threshold-selection yields $\tau=0.83$ on the calibration set. As shown in Figure~\ref{fig:metrics-threshold}, recall remains high across a broad range of thresholds, while precision increases at higher thresholds. 
Using $\tau=0.83$, we evaluate APK-level detection performance on the test set and examine generalization across malware families and compilation years.

\paragraph{Overall Detection Performance}

At $\tau=0.83$, Meta-Llama-3-70B with P-Hybrid achieves consistently high APK-level detection performance across all three test sets as shown in Table~\ref{tab:detection_performance}. Accuracy ranges from 96.55\% to 97.34\%, recall from 96.65\% to 99.00\%, and F1 from 94.69\% to 97.14\%.
The family-based evaluation misses 8 of 798 malware APKs, whereas the time-based evaluation misses 25 of 747. Both evaluations produce the same 56 false positives among the shared benign APKs. Thus, the remaining errors are dominated by benign applications classified as malicious rather than undetected malware.

\begin{table}[ht!]
\centering
\caption{APK-level detection performance of Meta-Llama-3-70B with P-Hybrid on the test set at $\tau=0.83$}
\label{tab:detection_performance}
\renewcommand{\arraystretch}{0.85}
\resizebox{.93\columnwidth}{!}{%
\begin{tabular}{lcccccc}
\hline
\textbf{Dataset (test APKs)} &
\textbf{Acc. (\%)} &
\textbf{Prec. (\%)} &
\textbf{Rec. (\%)} &
\textbf{F1 (\%)}  \\
\hline
Family-based (2{,}402) & 97.34 & 93.38 & 99.00 & 96.11 \\
Time-based (2{,}351)   & 96.55 & 92.80 & 96.65 & 94.69 \\
Combined (3{,}149)     & 97.17 & 96.43 & 97.86 & 97.14 \\
\hline
\end{tabular}%
}
\vspace{-5mm}
\end{table}

\paragraph{Family-Wise Generalization}

Detection remains high across malware families. Across the 100 families in the family-based test set, each represented by seven or eight APKs, the mean detection rate is 99.0\%, with 93 families achieving perfect detection. The eight missed malware APKs are spread across the remaining seven families. \texttt{smsspy} shows the lowest detection rate at 75\%, with two missed samples. The other six families achieve 87.5\% detection with one missed sample each. These are \texttt{commplat}, \texttt{dianru}, \texttt{opfake}, \texttt{secneo}, \texttt{smsthief}, and \texttt{vdloader}.

\paragraph{Temporal Generalization}

\begin{figure}[ht!]
\centering
\includegraphics[width=0.85\linewidth]{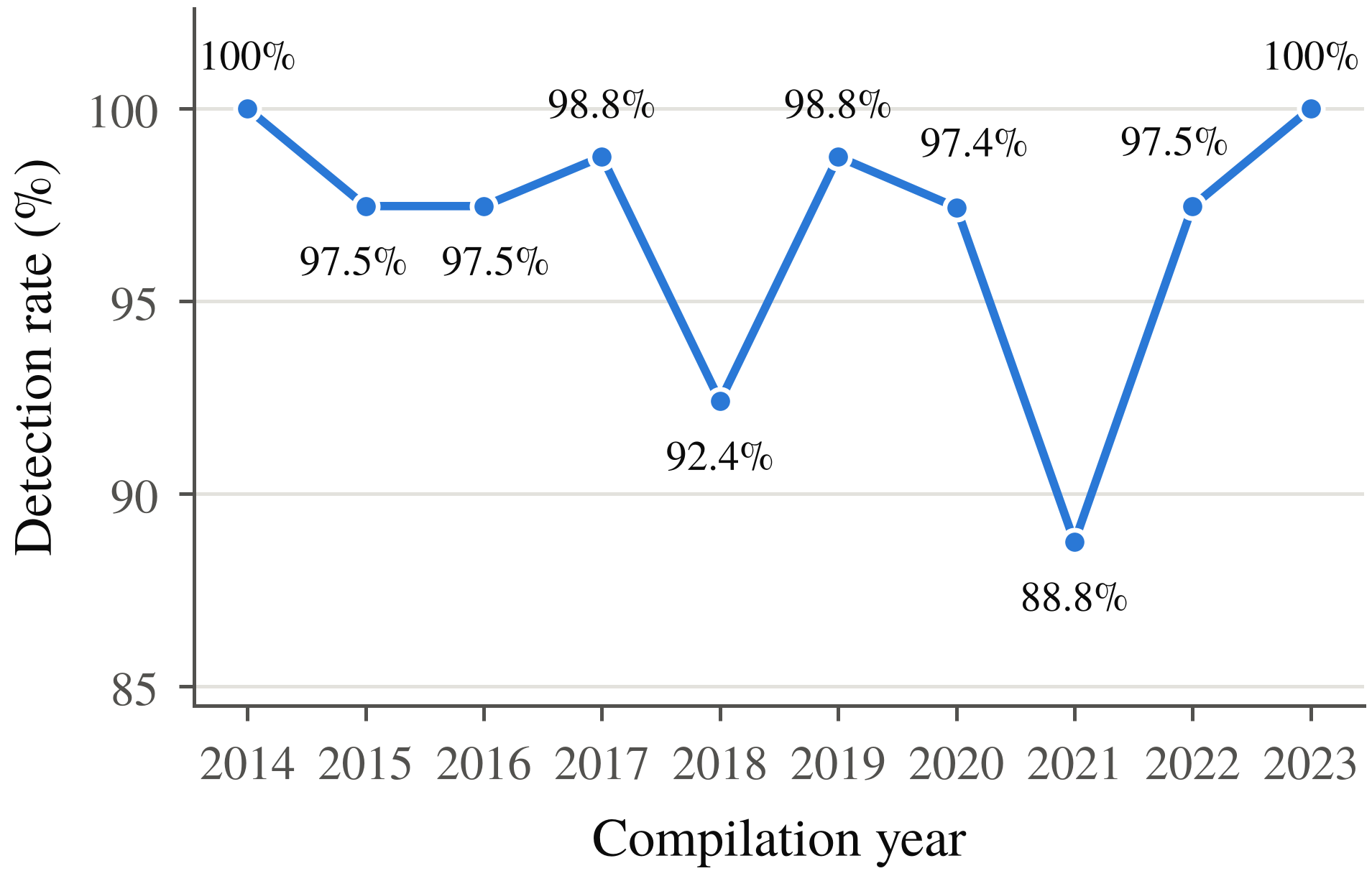}
\caption{Per-year APK-level detection rate of Meta-Llama-3-70B with P-Hybrid at $\tau = 0.83$.}
\label{fig:temporal}
\vspace{-2mm}
\end{figure}

Detection also remains high across malware compilation years. The time-based test set contains 747 malware APKs, with 78 to 80 samples for each year from 2014 to 2022 and 33 samples for 2023. As shown in Fig.~\ref{fig:temporal}, the per-year detection rate ranges from 88.8\% to 100\%, with no consistent temporal decline. Detection reaches 100\% for 2014 and 2023, although the 2023 result uses a smaller sample. The lowest rate occurs in 2021 at 88.8\%.

\textbf{Finding:} 
Meta-Llama-3-70B with P-Hybrid achieves 97.17\% accuracy, 97.86\% recall, and 97.14\% F1 on the combined AndroZoo \cite{allix2016androzoo} test set at the selected threshold. Detection remains high across both malware families and compilation years, with no broad family-level or temporal decline in detection performance. 

\textbf{Overall Finding} Across the evaluated tasks, we observe a substantial gap between malware detection performance and fine-grained analytical reliability. We refer to this recurring discrepancy as the \textit{MalMIRAGE effect}. While the best-performing configuration achieves strong class- and APK-level detection, method localization remains limited, and behavioral claims show substantially weaker agreement with independent code-level and threat-model references.

\section{Limitations}
\label{sec:limitations}

The evaluation is subject to several limitations. First, the manually annotated benchmark contains 105 applications from 7 malware variants and therefore captures only a subset of the diversity found in Android malware. However, to the best of our knowledge, it is the only publicly available dataset providing the class/method-level annotations. At the method level, the annotations cover both methods directly performing malicious operations and those that support them. The larger-scale AndroZoo \cite{allix2016androzoo} evaluation broadens the empirical coverage at the APK level.

The evaluation is also subject to methodological limitations. Because inference on a single application can take several hours, each model–prompt configuration was evaluated only once. In addition, FlowDroid may miss flows involving reflection, native code, or obfuscation, while the MobSF-derived ATT\&CK mapping provides an approximate behavioral reference. Thus, some apparent disagreements may reflect incomplete reference coverage rather than incorrect LLM predictions. 

Finally, the analysis is constrained by the context window of the evaluated models. Because the complete decompiled code of an APK generally exceeds the context window, applications are analyzed class by class. While this preserves the code context within individual classes, it may obscure dependencies and behavioral interactions that span multiple classes. Further investigation into the localization of supporting methods, particularly when broader contextual information is provided, is part of our ongoing work.

\section{Conclusions}
\label{sec:conclusions}

This study evaluates the reliability of LLMs for Android malware analysis across class-level detection, method-level localization, data leakage, and MITRE ATT\&CK for Mobile alignment. We evaluate diverse LLMs under four prompting strategies on a manually annotated dataset and further assess the best-performing configuration at scale on AndroZoo. The results show that strong detection performance does not necessarily translate into reliable localization or behavioral interpretation. We characterize this discrepancy as the \textit{MalMIRAGE effect}, highlighting the risk of interpreting strong malware detection performance as evidence of broader analytical reliability. In particular, method-level localization remains limited, and plausible LLM outputs are not always supported by code-level evidence or valid threat mappings. Overall, these findings support the use of LLMs as assistants for Android malware analysis rather than as standalone analysis tools.

\bibliographystyle{IEEEtran}
\bibliography{sample}

@IEEEtranBSTCTL{IEEEexample:BSTcontrol,
  CTLuse_forced_etal       = "yes",
  CTLmax_names_forced_etal = "6",
  CTLnames_show_etal       = "1"
}

@misc{statista2023,
  author       = {{SonicWall}},
  title        = {Annual number of new malware variants detected worldwide from 2019 to 2023},
  howpublished = {Statista},
  year         = {2024},
  note         = {Accessed: May 5, 2026},
  url          = {https://www.statista.com/statistics/1491093/new-malware-variants-detected-worldwide/}
}

@misc{statistaDetected,
  author       = {{Kaspersky (Securelist)}},
  title        = {Number of detected malicious installation packages on mobile devices worldwide from 4th quarter 2015 to 2nd quarter 2025},
  howpublished = {Statista},
  year         = {2025},
  note         = {Accessed: May 5, 2026},
  url          = {https://www.statista.com/statistics/653680/volume-of-detected-mobile-malware-packages/}
}

@online{mitre_attack_mobile,
  author  = {{MITRE}},
  title   = {{MITRE ATT\&CK for Mobile}},
  url     = {https://attack.mitre.org/matrices/mobile/},
  note    = {Accessed: Oct. 3, 2026}
}

@misc{mobsf,
  author       = {{MobSF}},
  title        = {{Mobile Security Framework (MobSF)}},
  url          = {https://github.com/MobSF/Mobile-Security-Framework-MobSF},
  note         = {Accessed: Oct. 3, 2026}
}

@misc{Lily_Cybersecurity_7B,
  author       = {{Sego Lily Labs}},
  title        = {{Lily-Cybersecurity-7B: A Fine-Tuned Cybersecurity Model}},
  year         = {2024},
  url          = {https://huggingface.co/segolilylabs/Lily-Cybersecurity-7B-v0.2},
  note         = {Accessed: Feb. 14, 2025}
}

@misc{WhiteRabbitNeo2025,
  author       = {{WhiteRabbitNeo}},
  title        = {{WhiteRabbitNeo} - {AI} for Cybersecurity},
  year         = {2025},
  url          = {https://www.whiterabbitneo.com/},
  note         = {Accessed: Feb. 25, 2025}
}

@misc{Tunstall2023starchat-alpha,
  author       = {Tunstall, Lewis and Lambert, Nathan and Rajani, Nazneen and Beeching, Edward and Le Scao, Teven and von Werra, Leandro and Han, Sheon and Schmid, Philipp and Rush, Alexander},
  title        = {Creating a Coding Assistant with {StarCoder}},
  howpublished = {Hugging Face Blog},
  year         = {2023},
  url          = {https://huggingface.co/blog/starchat}
}

@misc{yuan2023evaluating,
  title   = {Evaluating instruction-tuned large language models on code comprehension and generation},
  author  = {Yuan, Zhiqiang and Liu, Junwei and Zi, Qiancheng and Liu, Mingwei and Peng, Xin and Lou, Yiling},
  howpublished = {arXiv:2308.01240},
  year    = {2023}
}

@misc{li2024enhancing,
  title   = {Enhancing {Android} Malware Detection: The Influence of {ChatGPT} on Decision-centric Task},
  author  = {Li, Yao and Fang, Sen and Zhang, Tao and Cai, Haipeng},
  howpublished = {arXiv:2410.04352},
  year    = {2024}
}

@misc{zahan2025leveraginglargelanguagemodels,
  title   = {Leveraging Large Language Models to Detect npm Malicious Packages},
  author  = {Zahan, Nusrat and Burckhardt, Philipp and Lysenko, Mikola and Aboukhadijeh, Feross and Williams, Laurie},
  howpublished = {arXiv:2403.12196},
  year    = {2025}
}

@misc{sánchez2024transferlearningpretrainedlarge,
  title   = {Transfer Learning in Pre-Trained Large Language Models for Malware Detection Based on System Calls},
  author  = {S{\'a}nchez S{\'a}nchez, Pedro Miguel and Huertas Celdr{\'a}n, Alberto and Bovet, G{\'e}r{\^o}me and Mart{\'i}nez P{\'e}rez, Gregorio},
  howpublished = {arXiv:2405.09318},
  year    = {2024}
}

@misc{kojima2023largelanguagemodelszeroshot,
  title   = {Large Language Models are Zero-Shot Reasoners},
  author  = {Kojima, Takeshi and Gu, Shixiang Shane and Reid, Machel and Matsuo, Yutaka and Iwasawa, Yusuke},
  howpublished = {arXiv:2205.11916},
  year    = {2023}
}

@misc{reynolds2021promptprogramminglargelanguage,
  title   = {Prompt Programming for Large Language Models: Beyond the Few-Shot Paradigm},
  author  = {Reynolds, Laria and McDonell, Kyle},
  howpublished = {arXiv:2102.07350},
  year    = {2021}
}

@misc{deepseekllm2024,
  author  = {{DeepSeek-AI}},
  title   = {{DeepSeek LLM}: Scaling Open-Source Language Models with Longtermism},
  howpublished = {arXiv:2401.02954},
  year    = {2024}
}

@misc{roziere2023codellama,
  author  = {Rozi{\`e}re, Baptiste and Gehring, Jonas and Gloeckle, Fabian and Sootla, Sten and Gat, Itai and Tan, Xiaoqing Ellen and Adi, Yossi and Liu, Jingyu and Sauvestre, Romain and Remez, Tal and Rapin, J{\'e}r{\'e}my and Kozhevnikov, Artyom and Evtimov, Ivan and Bitton, Joanna and Bhatt, Manish and Canton Ferrer, Cristian and Grattafiori, Aaron and Xiong, Wenhan and D{\'e}fossez, Alexandre and Copet, Jade and Azhar, Faisal and Touvron, Hugo and Martin, Louis and Usunier, Nicolas and Scialom, Thomas and Synnaeve, Gabriel},
  title   = {{Code Llama}: Open Foundation Models for Code},
  howpublished = {arXiv:2308.12950},
  year    = {2023}
}

@misc{grattafiori2024llama3,
  author  = {Grattafiori, Aaron and others},
  title   = {The {Llama 3} Herd of Models},
  howpublished = {arXiv:2407.21783},
  year    = {2024}
}

@inproceedings{arzt2014flowdroid,
  author    = {Arzt, Steven and Rasthofer, Siegfried and Fritz, Christian and Bodden, Eric and Bartel, Alexandre and Klein, Jacques and Le Traon, Yves and Octeau, Damien and McDaniel, Patrick},
  title     = {{FlowDroid}: Precise Context, Flow, Field, Object-Sensitive and Lifecycle-Aware Taint Analysis for {Android} Apps},
  booktitle = {Proc. 35th ACM SIGPLAN Conf. Program. Lang. Design Implement. (PLDI)},
  pages     = {259--269},
  year      = {2014}
}

@inproceedings{chen2023diversevul,
  title     = {{DiverseVul}: A new vulnerable source code dataset for deep learning based vulnerability detection},
  author    = {Chen, Yizheng and Ding, Zhoujie and Alowain, Lamya and Chen, Xinyun and Wagner, David},
  booktitle = {Proc. 26th Int. Symp. Res. Attacks, Intrusions Defenses (RAID)},
  pages     = {654--668},
  year      = {2023}
}

@inproceedings{ullah2024llms,
  title     = {{LLMs} Cannot Reliably Identify and Reason About Security Vulnerabilities (Yet?): A Comprehensive Evaluation, Framework, and Benchmarks},
  author    = {Ullah, Saad and Han, Mingji and Pujar, Saurabh and Pearce, Hammond and Coskun, Ayse and Stringhini, Gianluca},
  booktitle = {Proc. IEEE Symp. Secur. Privacy (SP)},
  year      = {2024}
}

@inproceedings{fang2024large,
  title     = {Large language models for code analysis: Do {LLMs} really do their job?},
  author    = {Fang, Chongzhou and Miao, Ning and Srivastav, Shaurya and Liu, Jialin and Zhang, Ruoyu and Fang, Ruijie and Tsang, Ryan and Nazari, Najmeh and Wang, Han and Homayoun, Houman and others},
  booktitle = {Proc. 33rd USENIX Secur. Symp.},
  pages     = {829--846},
  year      = {2024}
}

@inproceedings{liu2024review,
  title     = {A review of advancements and applications of pre-trained language models in cybersecurity},
  author    = {Liu, Zefang},
  booktitle = {Proc. 12th Int. Symp. Digit. Forensics Secur. (ISDFS)},
  pages     = {1--10},
  year      = {2024}
}

@inproceedings{rahali2021malbert,
  title     = {{MalBERT}: Malware detection using bidirectional encoder representations from transformers},
  author    = {Rahali, Abir and Akhloufi, Moulay A},
  booktitle = {Proc. IEEE Int. Conf. Syst., Man, Cybern. (SMC)},
  pages     = {3226--3231},
  year      = {2021}
}

@inproceedings{FastChat2025,
  title     = {Judging {LLM}-as-a-Judge with {MT-Bench} and {Chatbot Arena}},
  author    = {Zheng, Lianmin and Chiang, Wei-Lin and Sheng, Ying and Zhuang, Siyuan and Wu, Zhanghao and Zhuang, Yonghao and Lin, Zi and Li, Zhuohan and Li, Dacheng and Xing, Eric P. and Zhang, Hao and Gonzalez, Joseph E. and Stoica, Ion},
  booktitle = {Proc. Adv. Neural Inf. Process. Syst. (NeurIPS), Datasets Benchmarks Track},
  pages     = {46595--46623},
  year      = {2023}
}

@inproceedings{10670668,
  author    = {Hossain, Al Amin and PK, Mithun Kumar and Zhang, Junjie and Amsaad, Fathi},
  title     = {Malicious Code Detection Using {LLM}},
  booktitle = {Proc. IEEE Nat. Aerosp. Electron. Conf. (NAECON)},
  pages     = {414--416},
  year      = {2024}
}

@inproceedings{Poster,
  author    = {Xue, Di and Zhao, Gang and Fan, Zhongqi and Li, Wei and Xu, Yahong and Liu, Zhen and Liu, Yin and Yuan, Zhongliang},
  title     = {Poster: An Exploration of Large Language Models in Malicious Source Code Detection},
  booktitle = {Proc. ACM SIGSAC Conf. Comput. Commun. Secur. (CCS)},
  pages     = {4940--4942},
  year      = {2024}
}

@inproceedings{he2025benchmarking,
  title     = {On benchmarking code {LLMs} for {Android} malware analysis},
  author    = {He, Yiling and She, Hongyu and Qian, Xingzhi and Zheng, Xinran and Chen, Zhuo and Qin, Zhan and Cavallaro, Lorenzo},
  booktitle = {Proc. 34th ACM SIGSOFT Int. Symp. Softw. Test. Anal. (ISSTA)},
  pages     = {153--160},
  year      = {2025}
}

@inproceedings{allix2016androzoo,
  author    = {Allix, Kevin and Bissyand{\'e}, Tegawend{\'e} F. and Klein, Jacques and Le Traon, Yves},
  title     = {{AndroZoo}: Collecting Millions of {Android} Apps for the Research Community},
  booktitle = {Proc. 13th Int. Conf. Mining Softw. Repositories (MSR)},
  pages     = {468--471},
  year      = {2016}
}

@inproceedings{euphony,
  author    = {Hurier, M{\'e}d{\'e}ric and Suarez-Tangil, Guillermo and Dash, Santanu Kumar and Bissyand{\'e}, Tegawend{\'e} F. and Le Traon, Yves and Klein, Jacques and Cavallaro, Lorenzo},
  title     = {Euphony: Harmonious Unification of Cacophonous Anti-Virus Vendor Labels for {Android} Malware},
  booktitle = {Proc. 14th Int. Conf. Mining Softw. Repositories (MSR)},
  pages     = {425--435},
  year      = {2017}
}

@inproceedings{arp2014drebin,
  title     = {Drebin: Effective and Explainable Detection of {Android} Malware in Your Pocket},
  author    = {Arp, Daniel and Spreitzenbarth, Michael and H{\"u}bner, Malte and Gascon, Hugo and Rieck, Konrad},
  booktitle = {Proc. Netw. Distrib. Syst. Secur. Symp. (NDSS)},
  year      = {2014}
}

@inproceedings{mariconti2017mamadroid,
  title     = {{MaMaDroid}: Detecting {Android} Malware by Building {Markov} Chains of Behavioral Models},
  author    = {Mariconti, Enrico and Onwuzurike, Lucky and Andriotis, Panagiotis and De Cristofaro, Emiliano and Ross, Gordon J. and Stringhini, Gianluca},
  booktitle = {Proc. 24th Netw. Distrib. Syst. Secur. Symp. (NDSS)},
  year      = {2017}
}

@article{rahalimalbertv2,
  title   = {{MalBERTv2}: Code aware {BERT}-based model for malware identification},
  author  = {Rahali, Abir and Akhloufi, Moulay A},
  journal = {Big Data Cogn. Comput.},
  volume  = {7},
  number  = {2},
  pages   = {60},
  year    = {2023}
}

@article{wu2021xmal,
  title   = {Why an {Android} app is classified as malware: Toward malware classification interpretation},
  author  = {Wu, Bozhi and Chen, Sen and Gao, Cuiyun and Fan, Lingling and Liu, Yang and Wen, Weiping and Lyu, Michael R},
  journal = {ACM Trans. Softw. Eng. Methodol.},
  volume  = {30},
  number  = {2},
  pages   = {1--29},
  year    = {2021}
}

@article{ipek2026explainable,
  title   = {Explainable {Android} malware detection and malicious code localization using graph attention},
  author  = {Ipek, Merve Cigdem and Sen, Sevil},
  journal = {J. Inf. Secur. Appl.},
  volume  = {98},
  pages   = {104385},
  year    = {2026}
}

@article{wang2025unique,
  title   = {Unique security and privacy threats of large language models: A comprehensive survey},
  author  = {Wang, Shang and Zhu, Tianqing and Liu, Bo and Ding, Ming and Ye, Dayong and Zhou, Wanlei and Yu, Philip},
  journal = {ACM Comput. Surv.},
  volume  = {58},
  number  = {4},
  pages   = {1--36},
  year    = {2025}
}

@article{zheng2026maleval,
  title   = {Is ``Knowing It's Malicious'' Enough? {E}valuating {LLMs} for Fine-Grained Malware Behavior Auditing},
  author  = {Zheng, Xinran and Qian, Xingzhi and He, Yiling and Yang, Shuo and Cavallaro, Lorenzo},
  journal = {Proc. ACM Softw. Eng.},
  volume  = {3},
  number  = {ISSTA},
  pages   = {ISSTA096:1--ISSTA096:22},
  year    = {2026}
}

\end{document}